\documentclass[aps,prd,reprint,footinbib,superscriptaddress,showkeys]{revtex4-2}

\usepackage{amsmath}
\usepackage{graphicx}
\usepackage{dcolumn}
\usepackage{bm}
\usepackage[table,svgnames,dvipsnames]{xcolor}
\usepackage[mathlines]{lineno}
\usepackage[normalem]{ulem}
\usepackage{graphicx}
\usepackage{graphics}
\usepackage{dcolumn}
\usepackage{bm}
\usepackage{cases}
\usepackage{booktabs}
\usepackage{multirow}
\usepackage{makecell}
\usepackage{siunitx}
\usepackage{tabularx}
\usepackage{xspace}
\usepackage{soul} 
\graphicspath{{figs/}}
\usepackage{fontawesome}
\usepackage{enumitem}
\usepackage{orcidlink} 
\usepackage{hanging} 

\definecolor{linkblue}{rgb}{0.0,0.25,0.6}
\hypersetup{colorlinks=true, linkcolor=linkblue, citecolor=linkblue, urlcolor=linkblue}

\begin{document}

\title{Disentangling DESI dynamical dark energy from the Hubble tension:
A pressure-parametrized dark energy perspective}

\author{Purba Mukherjee}
\affiliation{Korea Astronomy and Space Science Institute, Daejeon 34055,
Republic of Korea}
\email{purba@kasi.re.kr}

\date{\today}

\begin{abstract}
Recent DESI BAO measurements hint towards dynamical dark energy (DE), while the tension between early- and late-Universe determinations of $H_0$ remains unresolved. We ask whether these two signals share
a common physical origin using a pressure-parametrized (PP) description of
DE. The DE pressure is expanded about the cosmological-constant
limit, and the energy density follows from the continuity equation. 
Pressure enters directly into the
Raychaudhuri equation and admits a multi-field $k$-essence realization, with each expansion term associated with a distinct
field. We constrain PP at first and second order (PP1 and PP2) using DESI
BAO, CMB, and Type Ia supernova data, and also consider an extension with
a negative cosmological constant (nCC) motivated by AdS-like vacua in
higher-dimensional constructions. We find that the DE evolution preferred
by the data and the upward shift in $H_0$ select \emph{different directions} 
in PP parameter space. With  unrestricted priors, PP2
allows richer evolution, including quintom-like phantom crossing, but shifts $H_0$
lower. The $k$-essence-motivated restricted sector, associated with assisted super-acceleration, instead selects thawing-phantom
evolution and shifts $H_0$ upward, more so in PP2.
For Planck+ACT+DESI, the restricted PP2 model reduces the discrepancy
with SH0ES to approximately $1.8\sigma$. However, with Planck+ACT+DESI+DES, the improvement in fit relative
to $\Lambda$CDM decreases from $\Delta\chi^2_{\rm MAP}=-16.16$ to $-4.05$
upon imposing these restrictions.
The PP1+nCC extension favors thawing-quintessence-like evolution of the
dynamical component while leaving $H_0$ comparatively stable.
These results highlight the distinction between the DE dynamics favored by DESI
and those required to alleviate the Hubble tension, motivating the
exploration of distinct physical mechanisms.
\end{abstract}


\maketitle

\section{Introduction}

The standard cosmological model, $\Lambda$CDM, serves as the baseline
framework for interpreting the cosmic microwave background (CMB), the
large-scale distribution of galaxies, and the expansion history of the
Universe~\cite{Planck:2018vyg,Tristram:2023haj,AtacamaCosmologyTelescope:2025blo}.
Its minimal dark energy (DE) sector attributes the late-time cosmic
acceleration~\cite{SupernovaSearchTeam:1998fmf,SupernovaCosmologyProject:1998vns}
to a constant vacuum energy~\cite{Sahni:1999gb},
an assumption now being tested by observations on two distinct fronts.
The first is the Hubble tension, the discrepancy between the value of
$H_0$ inferred from the CMB within $\Lambda$CDM and that measured using
the local distance ladder~\cite{Riess:2021jrx,Verde:2023lmm,Knox:2019rjx,
DiValentino:2021izs,Schoneberg:2021qvd}.
The second is the tantalizing indication from recent Dark Energy
Spectroscopic Instrument (DESI) results, particularly when baryon acoustic
oscillation (BAO) measurements are combined with
CMB and Type Ia supernova (SNIa) data, that DE may evolve with
time~\cite{DESI:2024mwx,DESI:2025zgx}.

Most cosmological analyses characterize DE through its equation of state
(EoS), commonly using the Chevallier--Polarski--Linder (CPL) form
$w(a)=w_0+w_a(1-a)$~\cite{Chevallier:2000qy,Linder:2002et}.
Beyond the CPL description, DESI has explored physically motivated
thawing, emergent and mirage classes, as well as more flexible
reconstructions~\cite{DESI:2024kob,DESI:2024aqx,DESI:2025fii}.
Independent studies have examined the implications of these measurements
for the DE density and expansion history~\cite{Cortes:2024lgw,Berti:2025phi,
Mukherjee:2024ryz,Mukherjee:2025ytj,Zhang:2025bmk}.
For recent reviews, see Refs.~\cite{Turyshev:2026ewm,Li:2026asg}.

The DE evolution favored by DESI need not coincide with that
required to alleviate the Hubble tension. 
The difficulty of resolving the Hubble tension through late-time
expansion modifications has been
highlighted 
in several analyses~\cite{Benevento:2020fev,Keeley:2022ojz,Pedrotti:2025ccw}.
Recent DESI-era studies further examine this distinction between evolving
DE and the absolute distance scale~\cite{Zhang:2025lam,Zhou:2026iar}.
We therefore ask whether these effects favor the same region of
a physically motivated DE parameter space.
Complementary to EoS parametrizations are 
explicit scalar-field models~\cite{Caldwell:1997ii,Zlatev:1998tr,
Copeland:2006wr, Raveri:2017qvt} and reconstructions of the expansion
history~\cite{Sahni:2006pa,Alam:2003fg,Shafieloo:2005nd,
Shafieloo:2007cs,Seikel:2012uu}.

While the DE EoS, $w=p_{\rm DE}/\rho_{\rm DE}$, is a derived ratio, 
pressure enters directly into the Raychaudhuri equation governing cosmic
acceleration,
\begin{align}
3 \, {\ddot{a}}/{a} = - {4\pi G} \left(\rho +3p \right)\, .
\end{align}
A time-dependent DE pressure therefore provides a direct signature of
departure from $\Lambda$.
In this work, we adopt the pressure parametrization (PP) introduced by
Sen~\cite{Sen:2007gk}, in which the DE pressure is expanded about the
cosmological-constant limit and the corresponding energy density is
obtained from the continuity equation.
For a homogeneous scalar field, pressure is identified with the
field Lagrangian. The $p_{\rm DE}$ expansion admits a multi-field
$k$-essence realization, with successive terms corresponding to
distinct fields~\cite{,Armendariz-Picon:2000nqq,Armendariz-Picon:2000ulo}, motivating physically informed priors on the
pressure parameters and allowing for assisted super-acceleration
\cite{Sen:2007gk}.
Although CPL and PP describe the same conserved DE component,
truncating the expansions of different physical quantities leads
to distinct families of expansion histories.

Recent observational constraints on the pressure parametrization
have been presented in Ref.~\cite{Cheng:2025lod}.
Here, we focus on whether the pressure dynamics favored by DESI
also shift the inferred $H_0$ toward the local SH0ES value, and how this
depends on the physical restrictions imposed on the DE sector. 
We constrain the pressure expansion at first and second order, denoted
PP1 and PP2, using DESI with Planck+ACT DR6 CMB
data~\cite{DESI:2025zgx,AtacamaCosmologyTelescope:2025blo}.
To examine the role of the local distance calibration,
we include DES-Dovekie and SH0ES-calibrated PantheonPlus supernovae.
We consider both unrestricted phenomenological priors and priors motivated
by the underlying multi-field $k$-essence construction.

Phantom DE is conventionally characterized by
$w<-1$~\cite{Caldwell:1999ew}.
Effective phantom behavior need not imply a fundamental phantom degree
of freedom, viz. modified gravity, interacting DE, metastable DE and braneworld scenarios
provide alternative interpretations~\cite{Chudaykin:2024gol,Giare:2024smz,
Sahni:2002dx,Shah:2025ayl, Mishra:2025goj,Mishra:2026tzn,Mukherjee:2026qzl,Mukherjee:2026lnb,Ganguly:2026mgu, Chakraborty:2025syu, Giare:2026opg, Giare:2024smz}.
The possibility of accommodating DESI observations with physical
quintessence has also been explored in coupled
scalar-field models~\cite{Liu:2026xfl,Babu:2026tfr}.
Other frameworks, such as bimetric gravity, have also been explored
in connection with both the DESI preference for evolving DE and the
Hubble tension~\cite{Hogas:2025ahb}.
We further extend PP1 by including a negative cosmological
constant (nCC), motivated by string-inspired higher-dimensional theories
and braneworld scenarios with an AdS-like
vacuum~\cite{Kachru:2003aw,Visinelli:2019qqu,Sen:2021wld,Mukherjee:2025myk}.
Although nondynamical, the nCC modifies the physical decomposition
of the DE sector and hence the inferred EoS of its evolving component.
This extension allows us to test whether the evolving component admits
a non-phantom interpretation and whether
this alternative decomposition affects the inferred $H_0$.

Our results illustrate that phantom crossing and an upward shift in
$H_0$ favor distinct regions of the PP parameter space, suggesting
potentially different physical origins.
DESI BAO measurements constrain distances relative to the sound
horizon $r_d$, while uncalibrated Type Ia supernovae constrain the relative
distance evolution across redshift, together probing the shape of the
late-time expansion history.
The Hubble tension instead concerns the absolute expansion scale and its
consistency with
the CMB acoustic scale;
its alleviation depends on the interplay between $r_d$, the
dimensionless expansion history $E(z)\equiv H(z)/H_0$, and the matter
density.
These requirements are related but not equivalent, and a single
modification of the late-time expansion may not satisfy
both~\cite{Verde:2023lmm,Keeley:2022ojz,Vagnozzi:2023nrq,Zhou:2026iar}.

This paper is organized as follows. Sec.~\ref{sec:theory} presents the
PP1 and PP2 DE models and the extension with a negative cosmological
constant. Sec.~\ref{sec:analysis} describes the datasets and analysis
methodology. Sec.~\ref{sec:results} presents the
observational constraints.
{Sec.~\ref{sec:summary} summarizes our findings.}
%

\section{Theoretical Framework}
\label{sec:theory}

We consider a separately conserved DE component whose pressure is expanded
in a Taylor series about the present epoch $a=1$, as
\begin{align}
p_{\rm DE}(a) = -p_0+ \sum_{n\geq1} \frac{1}{n!}(1-a)^n p_n \, .
\label{eq:pressure_expansion}
\end{align}
Truncating Eq.~\eqref{eq:pressure_expansion} at first order,
\begin{align}
p_{\rm DE}(a) = -p_0+p_1(1-a) \, ,
\label{eq:pp1}
\end{align}
defines the first-order pressure parametrization (PP1), while retaining
the quadratic term,
\begin{align}
p_{\rm DE}(a) = -p_0+p_1(1-a) +\frac{p_2}{2}(1-a)^2 \, ,
\label{eq:pp2}
\end{align}
gives the second-order pressure parametrization (PP2). We introduce the
dimensionless parameters
\begin{align}
\Omega_{{\rm DE},0}
&\equiv
\frac{\rho_{{\rm DE},0}}{\rho_{\rm c0}} \, ,
\\
\Omega_1
&\equiv
\frac{3}{4}\frac{p_1}{\rho_{\rm c0}} \, ,
\\
\Omega_2
&\equiv
\frac{3}{4}\frac{p_2}{\rho_{\rm c0}} \, ,
\label{eq:pressure_parameters}
\end{align}
where $\rho_{\rm c0}=3H_0^2/(8\pi G)$ is the present-day critical density. 
The DE density follows from the continuity equation,
\begin{align}
\dot{\rho}_{\rm DE} +3H\left(\rho_{\rm DE}+p_{\rm DE}\right) =0 \, .
\label{eq:continuity}
\end{align}
On integrating Eq.~\eqref{eq:continuity}, 
we obtain the normalized DE density as
\begin{align}
\frac{\rho_{\rm DE}(a)}{\rho_{\rm c0}}
=\Omega_{{\rm DE},0}+(a-1)
\left[\Omega_1+\frac{\Omega_2}{5}(3-2a)\right]\, ,
\label{eq:pp_density}
\end{align}
where $\Omega_2=0$ for PP1.
The constant term $p_0$ in
Eq.~\eqref{eq:pressure_expansion} is fixed by the present-day
normalization of the DE density, leaving $\Omega_1$ and $\Omega_2$ to
characterize departures from $\Lambda$CDM.
The corresponding EoS is then derived as
\begin{align}
w_{\rm DE}(a) = \frac{p_{\rm DE}(a)}{\rho_{\rm DE}(a)} \, .
\label{eq:wde}
\end{align}
The $\Lambda$CDM limit corresponds to $\Omega_1=\Omega_2=0$.

The pressure expansion also admits a field-theoretic interpretation.
For a homogeneous scalar field described by a Lagrangian
$\mathcal{L}(X,\phi)$~\cite{Garriga:1999vw,Armendariz-Picon:2000ulo},
\begin{align}
\begin{split}
    p_\phi &= \mathcal{L}(X,\phi)\, , \\
    \rho_\phi &= 2X\mathcal{L}_{,X}-\mathcal{L} \, ,
\end{split}
\end{align}
where $X=-\frac{1}{2}\nabla_\mu\phi\nabla^\mu\phi$. The expansion in
Eq.~\eqref{eq:pressure_expansion} admits a multi-field $k$-essence
realization in which successive pressure terms are associated with distinct
field components~\cite{Sen:2007gk}.
Although not unique, this realization motivates physically
informed restrictions on PP parameters. 

\noindent For PP1, the $k$-essence-motivated prior
requires
\begin{align}
\Omega_1>0 \, ,
\label{eq:pp1_prior}
\end{align}
while for PP2 we impose
\begin{align}
\Omega_2<0 \, ,
\qquad
\Omega_1+\Omega_2>0 \, .
\label{eq:pp2_prior}
\end{align}
In Eq.~\eqref{eq:pp_density}, the terms $\propto a$ and $a^2$
correspond to separately conserved components with intrinsic EoS
$w_1=-4/3$ and $w_2=-5/3$, respectively.
The conditions in Eq.~\eqref{eq:pp2_prior} ensure positive densities
for both components, admitting a background-level realization of
two-field assisted super-acceleration~\cite{Sen:2007gk} through
the purely kinetic Lagrangian
\begin{align}
\mathcal{L}=-\rho_{\rm vac}-c_1X_1^{1/8}-c_2X_2^{1/5}\,,
\label{eq:assisted_pp2}
\end{align}
where $c_i>0$ and
$\rho_{\rm vac}=\rho_{\rm c0}(\Omega_{{\rm DE},0}-\Omega_1-3\Omega_2/5)$.
This field-theoretic interpretation is subject to further stability
considerations~\cite{Garriga:1999vw,Vikman:2004dc}.

For a nonvanishing DE density, the phantom divide is reached
when $\rho_{\rm DE}+p_{\rm DE}=0$. Using
Eq.~\eqref{eq:pp_density}, we obtain 
\begin{align}
\frac{\rho_{\rm DE}+p_{\rm DE}}{\rho_{\rm c0}}
=-\frac{a}{3}\left(\Omega_1+\Omega_2-\frac45 a\Omega_2\right)\, .
\label{eq:pp2_enthalpy}
\end{align}
For PP2 with $\Omega_2\neq0$, phantom crossing occurs at 
\begin{align}
a_{\times}=\frac{5(\Omega_1+\Omega_2)}{4\Omega_2}\, ,
\label{eq:phantom_crossing}
\end{align}
provided $a_{\times}>0$ and
$\rho_{\rm DE}(a_{\times})\neq0$. The conditions in
Eq.~\eqref{eq:pp2_prior} exclude such a crossing.
{Outside the restricted sector, the two evolving
contributions can have opposite signs:
$\Omega_1+\Omega_2>0$ and $\Omega_2>0$ allow a crossing through
competing contributions to $\rho_{\rm DE}+p_{\rm DE}$.
This admits a quintom-like background interpretation~\cite{Feng:2004ad},
but does not uniquely specify a scalar-field Lagrangian.}

We also consider an extension in which the evolving
PP1
component is supplemented by a negative cosmological constant (nCC),
$\rho_{\Lambda}<0$, such that
\begin{align}
\rho_{\rm DE, \, eff} = \rho_{\Lambda}+\rho_{\phi}, \qquad
p_{\rm DE, \, eff} = -\rho_{\Lambda}+p_{\phi}\, .
\label{eq:ncc}
\end{align}
Here, $\rho_\phi$ and $p_\phi$ denote the density and pressure of the
evolving PP component. The effective EoS of the combined sector is
\begin{align}
w_{\rm DE}^{\rm eff}(a) = \frac{-\rho_{\Lambda}+p_{\phi}(a)}
{\rho_{\Lambda}+\rho_{\phi}(a)} \, .
\label{eq:weff}
\end{align}
A vanishing total DE density,
$\rho_{\Lambda}+\rho_{\phi}=0$, generically produces a pole in
$w_{\rm DE}^{\rm eff}$ rather than a regular phantom crossing \cite{Ganguly:2026mgu, Chakraborty:2025syu, Mukherjee:2026lnb, Mishra:2025goj}.
Since $\Omega_{\phi,0}=\Omega_{\rm DE,0}-\Omega_\Lambda$,
the EoS of the evolving component,
$w_\phi$,
generally differs from the effective EoS of the combined sector.

Finally, independent of the multi-field $k$-essence realization, we ask
whether a single canonical scalar field can represent  PP1~\cite{Copeland:2006wr,Sahni:2006pa}. For such a field,
\begin{align}
\rho_\phi+p_\phi = \dot{\phi}^{\,2}\geq0 \, .
\label{eq:canonical_condition}
\end{align}
Setting $\Omega_2=0$ for PP1 in Eq.~\eqref{eq:pp2_enthalpy} gives
\begin{align}
\frac{\rho_\phi+p_\phi}{\rho_{\rm c0}} = -\frac{a\Omega_1}{3} \, ,
\label{eq:rhop_pp1}
\end{align}
so that, for $a>0$, a canonical reconstruction requires $\Omega_1\leq0$.
This sector is therefore distinct from the multi-field
$k$-essence-motivated PP1 sector, for which $\Omega_1>0$.

\squeezetable
\begin{table}[ht]
\centering
\caption{Marginalized constraints on the PP1, PP2, and extended models.
Uncertainties are quoted at $68\%$ CL, while one-sided limits correspond
to $95\%$ CL. The restricted PP2 model satisfies $\Omega_2<0$ and
$\Omega_1+\Omega_2>0$. $H_0$ is in ${\rm km\,s^{-1}\,Mpc^{-1}}$.}
\label{tab:constraints}
\begingroup
\scriptsize
\renewcommand{\arraystretch}{1.35}
\setlength{\tabcolsep}{5pt}
\resizebox{\columnwidth}{!}{%
\begin{tabular}{@{}llcc@{}}
\toprule
\textbf{Model} & \textbf{Parameter}
& \texttt{PACT+DESI} & \texttt{PACT+DESI+DES} \\
\midrule
\multirow{4}{*}{PP1}
& $H_0$ & $68.9\pm 1.1$ & $67.46\pm 0.54$ \\
& $\Omega_{\rm m}$ & $0.2979\pm 0.0088$ & $0.3077\pm 0.0049$ \\
& $S_8$ & $0.8112\pm 0.0074$ & $0.8100\pm 0.0076$ \\
& $\Omega_1$ & $0.02^{+0.13}_{-0.12}$ & $-0.119\pm 0.065$ \\
\midrule
\multirow{4}{*}{PP1 ($\Omega_1>0$)}
& $H_0$ & $69.63^{+0.82}_{-1.1}$ & $68.57^{+0.31}_{-0.32}$ \\
& $\Omega_{\rm m}$ & $0.2908^{+0.0086}_{-0.0053}$ & $0.2996\pm 0.0037$ \\
& $S_8$ & $0.8114\pm 0.0074$ & $0.8140\pm 0.0070$ \\
& $\Omega_1$ & $<0.290$ & $<0.0635$ \\
\midrule
\multirow{5}{*}{PP2}
& $H_0$ & $62.3\pm 2.2$ & $67.30\pm 0.54$ \\
& $\Omega_{\rm m}$ & $0.366^{+0.026}_{-0.024}$ & $0.3124\pm 0.0054$ \\
& $S_8$ & $0.846^{+0.013}_{-0.010}$ & $0.8243\pm 0.0090$ \\
& $\Omega_1$ & $-3.23^{+0.98}_{-1.2}$ & $-0.96\pm 0.33$ \\
& $\Omega_2$ & $>2.81$ & $2.35\pm 0.89$ \\
\midrule
\multirow{5}{*}{PP2 (restricted)}
& $H_0$ & $70.58\pm 0.87$ & $68.87^{+0.35}_{-0.39}$ \\
& $\Omega_{\rm m}$ & $0.2840\pm 0.0068$ & $0.2975^{+0.0039}_{-0.0038}$ \\
& $S_8$ & $0.8119\pm 0.0074$ & $0.8150\pm 0.0072$ \\
& $\Omega_1$ & $0.227^{+0.084}_{-0.097}$ & $0.062^{+0.024}_{-0.036}$ \\
& $\Omega_2$ & $>-0.0763$ & $>-0.00686$ \\
\midrule
\multirow{5}{*}{PP1+$\Omega_\Lambda$}
& $H_0$ & $68.7\pm 1.1$ & $67.44\pm 0.55$ \\
& $\Omega_{\rm m}$ & $0.2979^{+0.0087}_{-0.0097}$ & $0.3078\pm 0.0051$ \\
& $S_8$ & $0.8109\pm 0.0074$ & $0.8103\pm 0.0073$ \\
& $\Omega_1$ & $0.014\pm 0.080$ & $-0.079^{+0.055}_{-0.046}$ \\
& $\Omega_\Lambda$ & $-0.42^{+0.35}_{-0.29}$ & $-0.43^{+0.35}_{-0.30}$ \\
\bottomrule
\end{tabular}%
}
\endgroup
\end{table}

\section{Data and analysis}
\label{sec:analysis}

\begin{figure*}[t]
\centering
\includegraphics[width=0.325\textwidth]{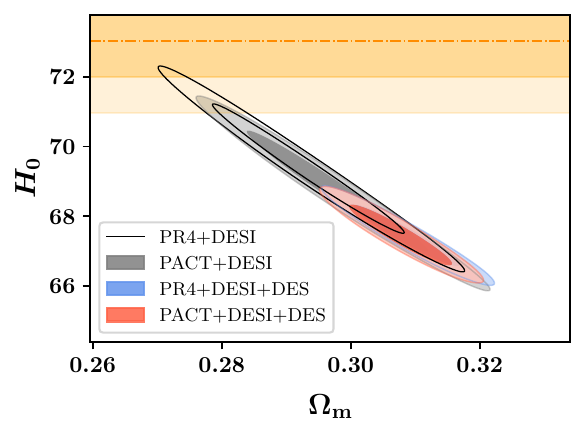}
\includegraphics[width=0.325\textwidth]{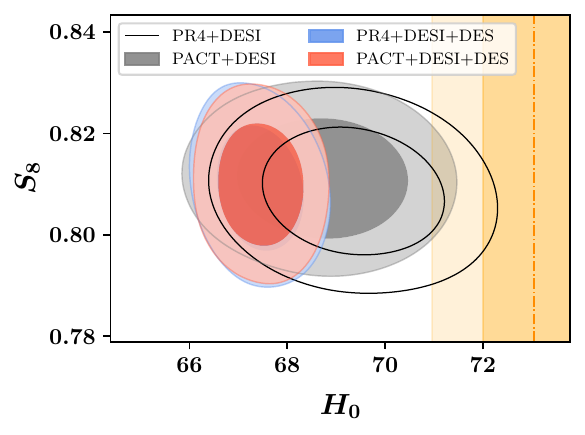}
\includegraphics[width=0.325\textwidth]{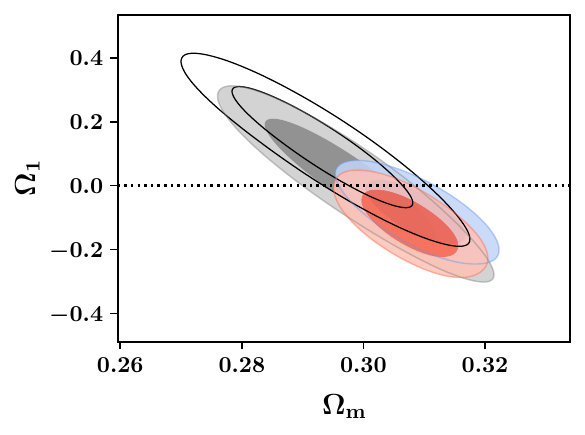}
\caption{PP1 constraints from \texttt{PR4+DESI} and \texttt{PACT+DESI}
with and without \texttt{DES} SNIa in the $\Omega_{\rm m}-H_0$,
$H_0-S_8$, and $\Omega_{\rm m}-\Omega_1$ planes. The shaded region
denotes the SH0ES constraint where applicable, and the line at $\Omega_1=0$
marks the $\Lambda$CDM limit.}
\label{fig:baseline_pp1}
\end{figure*}

\begin{figure*}
\centering
\includegraphics[width=0.32\textwidth]{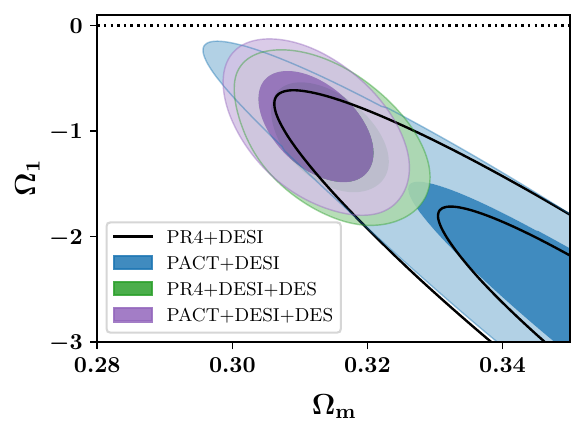}
\includegraphics[width=0.32\textwidth]{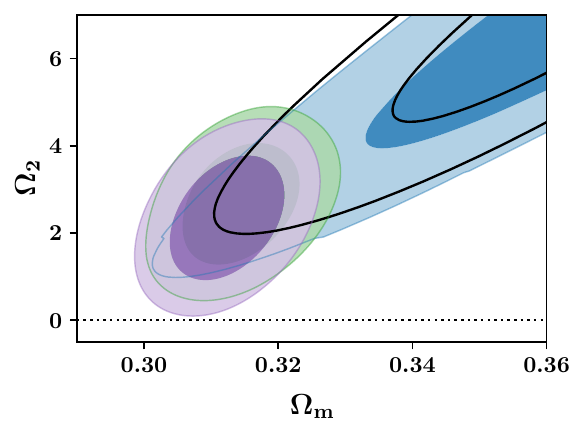}
\includegraphics[width=0.32\textwidth]{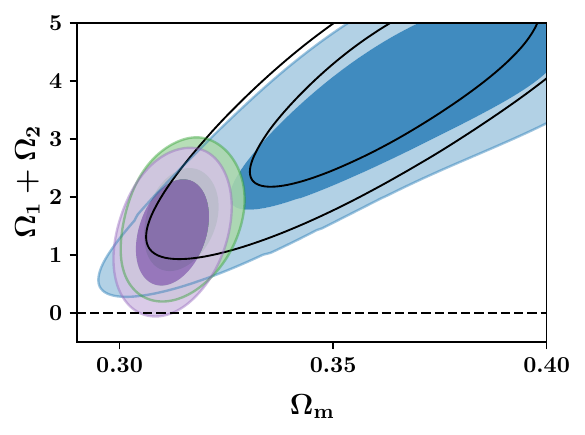}
\caption{PP2 constraints in the $\Omega_{\rm m}$ vs $\Omega_1$,
$\Omega_{\rm m}$ vs $\Omega_2$, and $\Omega_{\rm m}$ vs
$\Omega_1+\Omega_2$ planes. The horizontal lines mark $\Omega_1=0$,
$\Omega_2=0$, and $\Omega_1+\Omega_2=0$, with the latter defining the
boundary of the multi-field $k$-essence condition.}
\label{fig:baseline_pp2}
\end{figure*}


We undertake Bayesian inference with \texttt{Cobaya}~\cite{Torrado:2020dgo}
and a modified version of \texttt{CLASS}~\cite{Blas:2011rf}, where DE
perturbations are treated using the parameterized post-Friedmann
prescription~\cite{Hu:2008zd,Fang:2008sn}. We use
\texttt{GetDist}~\cite{Lewis:2019xzd} for post-processing and the
Gelman--Rubin statistic~\cite{Gelman:1992zz} to assess convergence.
We consider the following datasets:

\begin{enumerate}[left=0pt]
\item \textbf{Planck PR4 (\texttt{PR4}):}
CMB temperature and polarization measurements from the Planck PR4
release~\cite{Tristram:2023haj,Rosenberg:2022sdy}.

\item \textbf{Planck+ACT (\texttt{PACT}):}
ACT DR6 foreground-marginalized binned CMB
measurements~\cite{AtacamaCosmologyTelescope:2025blo,
AtacamaCosmologyTelescope:2025nti}, combined with the
\textit{PlanckActCut} likelihood
comprising Planck
TT spectra for $\ell<1000$, TE/EE spectra for $\ell<600$, and SRoll2
low-$\ell$ polarization.

\item \textbf{DESI DR2 BAO (\texttt{DESI}):}
DESI DR2 BAO measurements~\cite{DESI:2025zgx} of the transverse and radial
distance scales relative to the sound horizon at the drag epoch, $r_d$.

\item \textbf{DES-SN (\texttt{DES}):}
Uncalibrated SN-Ia distance measurements from the DES-Dovekie
five-year supernova sample~\cite{DES:2024jxu,DES:2024hip,
Popovic:2025glk,DES:2025sig}.

\item \textbf{PantheonPlus+SH0ES (\texttt{PPS}):}
SN-Ia distance modulus from the PantheonPlus
compilation~\cite{Scolnic:2021amr,Brout:2022vxf}, combined with the
SH0ES Cepheid-host calibration~\cite{Riess:2021jrx}.
\end{enumerate}
{We use these \texttt{abbreviations} (\textit{in brackets}) throughout to denote the individual
datasets and their combinations.}

In addition to the six standard cosmological parameters
$\left\{
\ln(10^{10}A_s),\,
n_s,\,
\Omega_{\rm b}h^2,\,
\Omega_{\rm cdm}h^2,\,
H_0,\,
\tau
\right\}$,
PP1 introduces the pressure parameter $\Omega_1$, while PP2 varies both
$\Omega_1$ and $\Omega_2$. The PP1+nCC extension additionally includes a
negative vacuum contribution, $\Omega_\Lambda<0$. We adopt flat priors
$\Omega_1\in[-1,\,1]$ for PP1, 
$\Omega_1,\,\Omega_2\in[-10,\,10]$ for PP2, and 
$\Omega_\Lambda\in[-1.4,\,0]$ 
for the PP1+nCC extension. 
The $k$-essence-motivated priors additionally satisfy 
Eqs.~\eqref{eq:pp1_prior} and \eqref{eq:pp2_prior}.
We refer to the cases without these restrictions as unrestricted
PP1 and PP2.

To investigate the implications for the Hubble tension, we compare the
$H_0$ constraints inferred from CMB+DESI with the SH0ES determination,
$H_0=73.04\pm1.04\,{\rm km\,s^{-1}\,Mpc^{-1}}$~\cite{Riess:2021jrx}.
For models whose CMB+DESI constraints agree with SH0ES within
$2\sigma$, we additionally examine the impact of including the
local distance calibration as a separate diagnostic analysis.
Since $\Lambda$CDM$ $ is nested within PP, we assess
the relative goodness of fit using differences in $\chi^2$ evaluated
at the maximum-a-posteriori (MAP) solutions, with $\Lambda$CDM and CPL
used as reference models.


\begin{figure*}[t]
\centering
\includegraphics[width=0.32\textwidth]{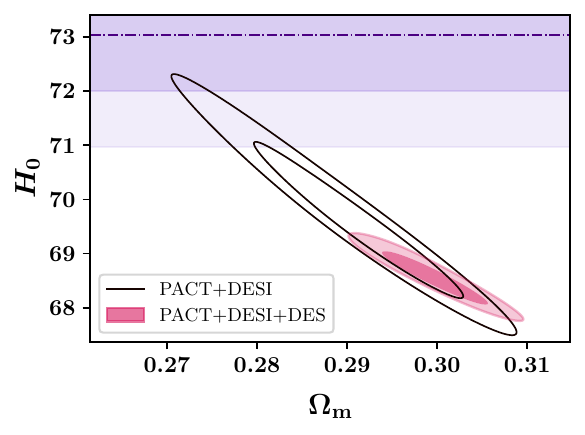}
\includegraphics[width=0.32\textwidth]{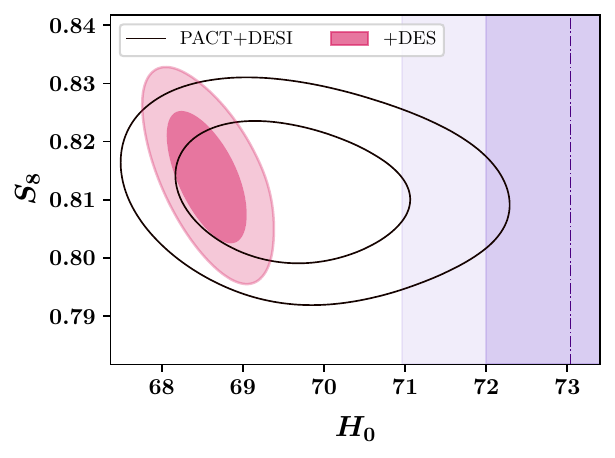}
\includegraphics[width=0.32\textwidth]{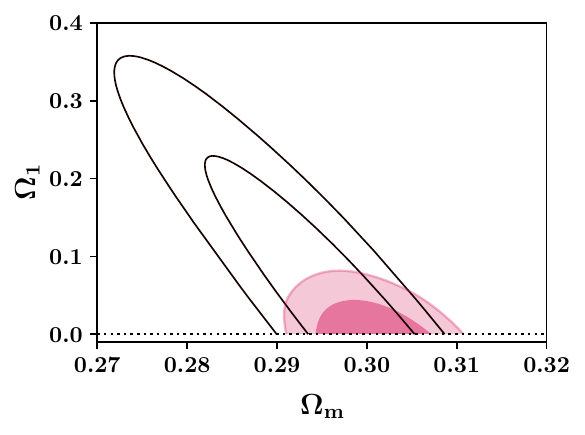}
\caption{PP1 constraints after imposing the multi-field $k$-essence
condition $\Omega_1>0$, shown for \texttt{PACT+DESI} and
\texttt{PACT+DESI+DES}.}
\label{fig:physical_pp1}
\end{figure*}

\begin{figure*}[t]
\centering
\includegraphics[width=0.32\textwidth]{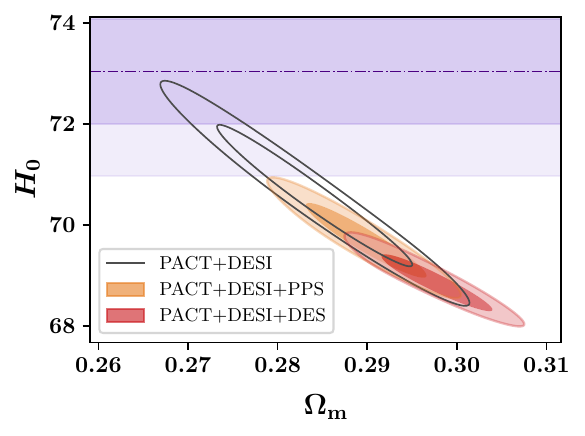}
\includegraphics[width=0.32\textwidth]{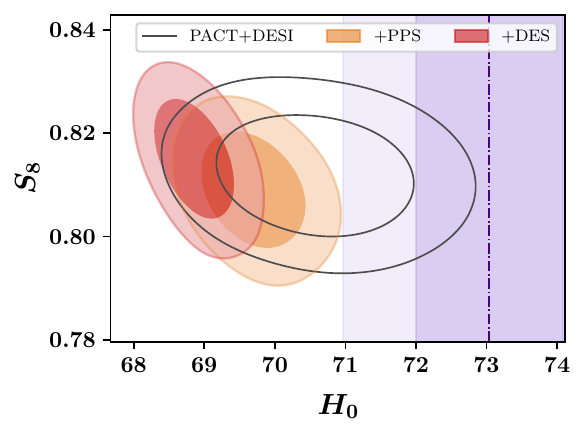}
\includegraphics[width=0.32\textwidth]{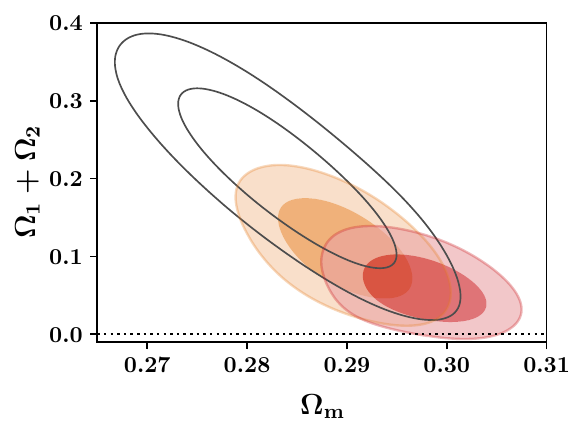}
\caption{PP2 constraints in the multi-field $k$-essence sector, defined by
$\Omega_2<0$ and $\Omega_1+\Omega_2>0$. The panels show the $\Omega_{\rm
m}-H_0$, $H_0-S_8$, and $\Omega_{\rm m}$ vs $\Omega_1+\Omega_2$
constraints for \texttt{PACT+DESI} and the corresponding \texttt{PPS} and
\texttt{DES} combinations.}
\label{fig:physical_pp2}
\end{figure*}

\section{Results}
\label{sec:results}

{We now present the cosmological constraints on the DE pressure
parametrization models for the different data combinations considered in
this work. }Unless otherwise stated, quoted uncertainties correspond to the
$68\%$ CL, while one-sided limits are given at $95\%$
CL. Table~\ref{tab:constraints} summarizes the marginalized parameter
constraints.

\subsection{Baseline PP1 constraints}
\label{subsec:pp1_baseline}

Figure~\ref{fig:baseline_pp1} shows the PP1 constraints for the CMB and
low-redshift data combinations. As a preliminary consistency check, our
\texttt{PR4+DESI} result, $H_0=69.3^{+1.1}_{-1.2}\,{\rm
km\,s^{-1}\,Mpc^{-1}}$, $\Omega_{\rm m}=0.293\pm0.009$,
$S_8=0.809\pm0.008$, and $\Omega_1=0.12\pm0.12$, is in excellent
agreement with the constraints reported in Ref.~\cite{Cheng:2025lod}\footnote{This agreement provides a useful methodological validation of our
implementation and analysis pipeline.}. We adopt \texttt{PACT+DESI} as the
baseline combination for the subsequent analysis, finding
$H_0=68.9\pm1.1\,{\rm km\,s^{-1}\,Mpc^{-1}}$, $\Omega_{\rm
m}=0.298^{+0.008}_{-0.009}$, $S_8=0.811\pm0.007$, and
$\Omega_1=0.02^{+0.13}_{-0.12}$. These constraints are consistent with
those from \texttt{PR4+DESI}, showing that the baseline PP1 results are
robust to the choice of CMB likelihood.

Including the DES-Dovekie SN sample, we compare the PP1 constraints with
the earlier DESY5-based PP1 results of Ref.~\cite{Cheng:2025lod}.
For \texttt{PR4+DESI+DES}, we obtain $\Omega_{\rm m}=0.3087\pm0.0052$,
$\Omega_1=-0.082\pm0.063$, and $H_0=67.44\pm0.55\,{\rm
km\,s^{-1}\,Mpc^{-1}}$. Compared with the previous Planck
PR3+DESI+DESY5 result, $\Omega_{\rm m}=0.3131\pm0.0053$ and
$\Omega_1=-0.162\pm0.067$,
the updated data combination
shifts the preferred region toward slightly lower $\Omega_{\rm m}$ and
less negative $\Omega_1$, reducing the preference for $\Omega_1<0$ from
about $2.4\sigma$ to $1.3\sigma$. For \texttt{PACT+DESI+DES}, we find
$\Omega_{\rm m}=0.3077\pm0.0049$, $\Omega_1=-0.119\pm0.065$, and
$H_0=67.46\pm0.54\,{\rm km\,s^{-1}\,Mpc^{-1}}$. The preference for
$\Omega_1<0$ is about $1.8\sigma$ for \texttt{PACT}, compared with
$1.3\sigma$ for \texttt{PR4}. In both cases, the DES-Dovekie sample
substantially narrows the $\Omega_{\rm m}$--$\Omega_1$ degeneracy while
leaving $H_0$ close to $67.5\,{\rm km\,s^{-1}\,Mpc^{-1}}$. A nonzero
$\Omega_1$ signals dynamical DE behavior, with $\Omega_1<0$ corresponding
to quintessence-like and $\Omega_1>0$ to a phantom-like EoS, provided
$\rho_{\rm DE}>0$.
Thus, the inclusion of uncalibrated supernova observations favors
quintessence-like evolution in PP1 without alleviating the Hubble tension.
The sensitivity of DE constraints to the supernova compilation
motivates careful consideration of calibration and modeling systematics
~\cite{DES:2024hip,Popovic:2025glk,DES:2025sig,Sharma:2025rmj,
Popovic:2026doa}.

\begin{figure*}[t]
\centering
\includegraphics[width=0.325\textwidth]{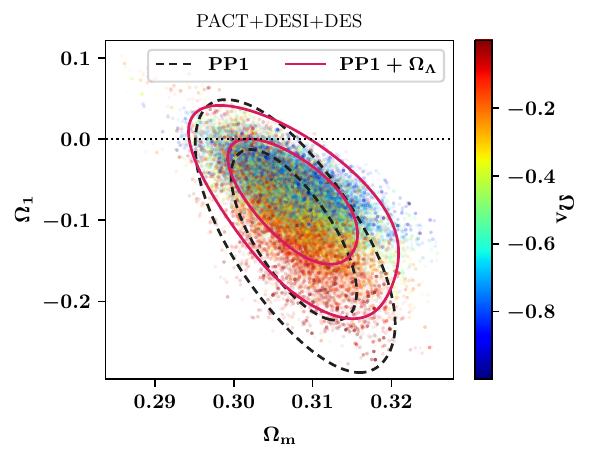}
\includegraphics[width=0.325\textwidth]{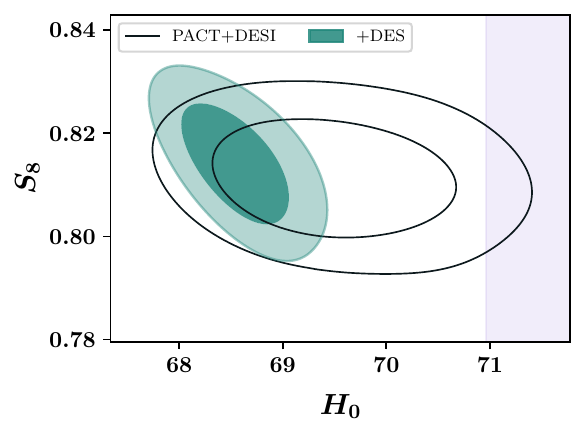}
\includegraphics[width=0.325\textwidth]{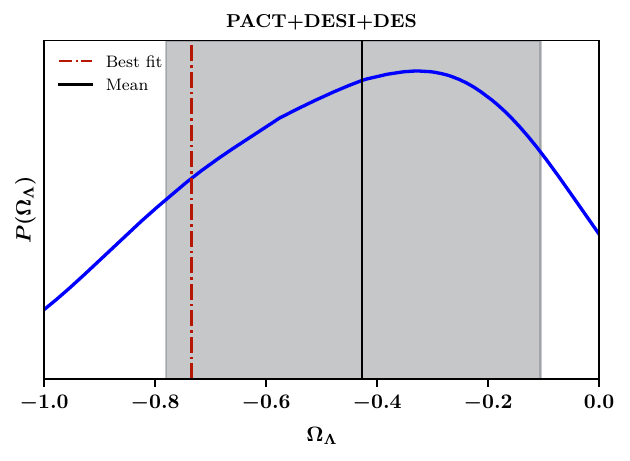}
\caption{Constraints on the PP1+$\Omega_{\Lambda}$ model with a negative
cosmological constant (nCC), $\Omega_{\Lambda}<0$, for
\texttt{PACT+DESI+DES}. The left panel shows the $(\Omega_{\rm
m},\Omega_1)$ constraints, with samples colored by $\Omega_{\Lambda}$ to
illustrate the $\Omega_1$--nCC degeneracy. The middle panel compares the
corresponding $(H_0,S_8)$ constraints with PP1, while the right panel
shows the marginalized posterior of $\Omega_{\Lambda}$.}
\label{fig:ncc_contours}
\end{figure*}

\begin{figure*}[t]
\centering
\includegraphics[width=0.4\textwidth]{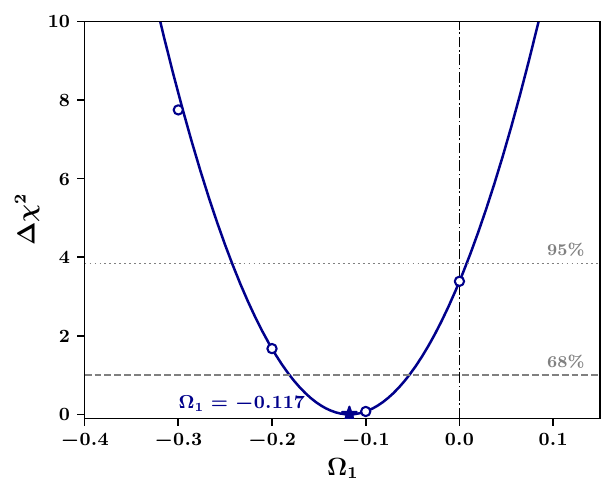}
\includegraphics[width=0.4\textwidth]{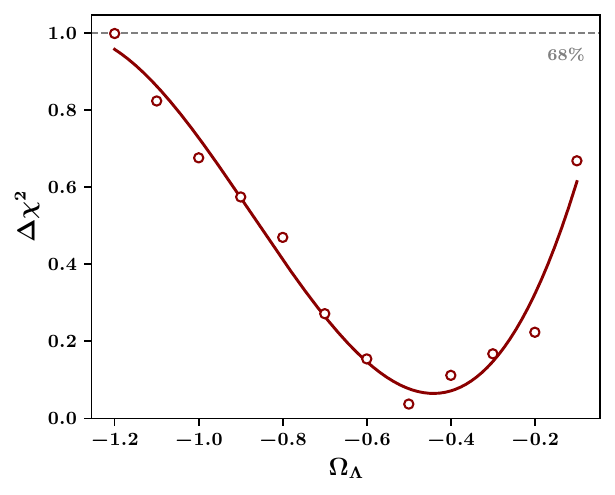}
\caption{Profile likelihoods for $\Omega_1$ (left) and $\Omega_\Lambda$
(right) for \texttt{PACT+DESI+DES} in the PP1+nCC model. The $\Omega_1$
profile has a minimum near $\Omega_{1, \rm min}=-0.117$;
the horizontal lines mark the $1\sigma$ (68\%) and $2\sigma$ (95\%) CL
thresholds. The $\Omega_\Lambda$ profile is nearly flat, with a shallow
variation across a broad range of negative $\Omega_\Lambda$.}
\label{fig:profiles}
\end{figure*}

\subsection{
Unrestricted PP2 constraints}
\label{subsec:pp2_baseline}

\begin{figure*}[t]
\centering
\includegraphics[width=0.32\textwidth]{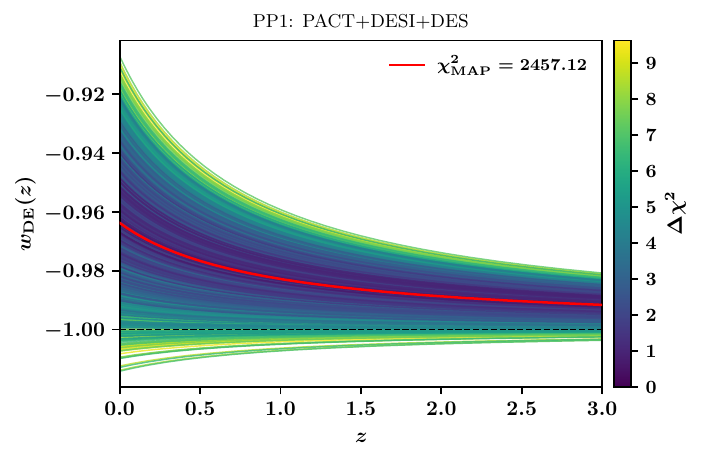}
\includegraphics[width=0.32\textwidth]{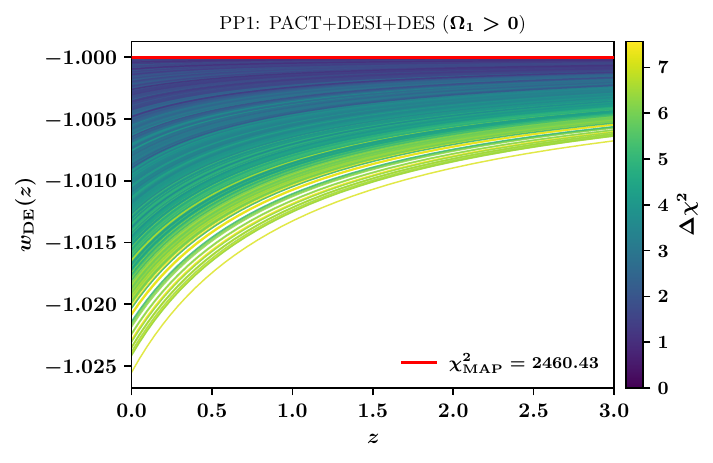}
\includegraphics[width=0.32\textwidth]{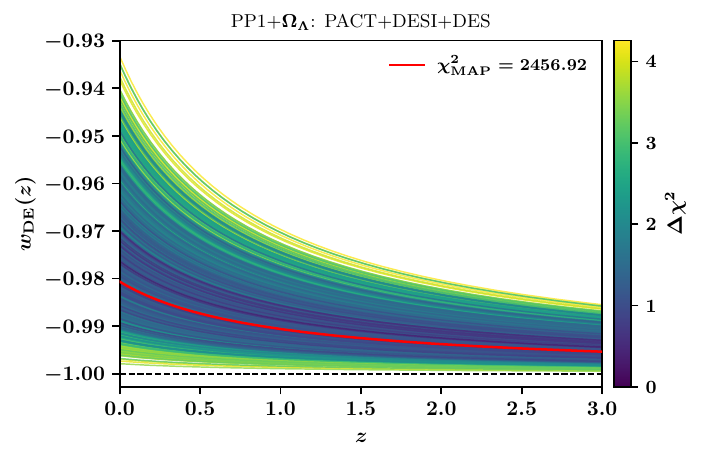}
\caption{Reconstructed PP1 EoS for \texttt{PACT+DESI+DES}. From left to
right: unrestricted priors; the multi-field $k$-essence sector with
$\Omega_1>0$; and the PP1+$\Omega_\Lambda$ model with $\Omega_\Lambda<0$; $w_{\rm DE}$ for evolving PP component
rather than the composite $w_{\rm DE}^{\rm eff}$. 
}
\label{fig:w_reconstruction}
\end{figure*}

\begin{figure*}[t]
\centering
\includegraphics[width=0.325\textwidth]{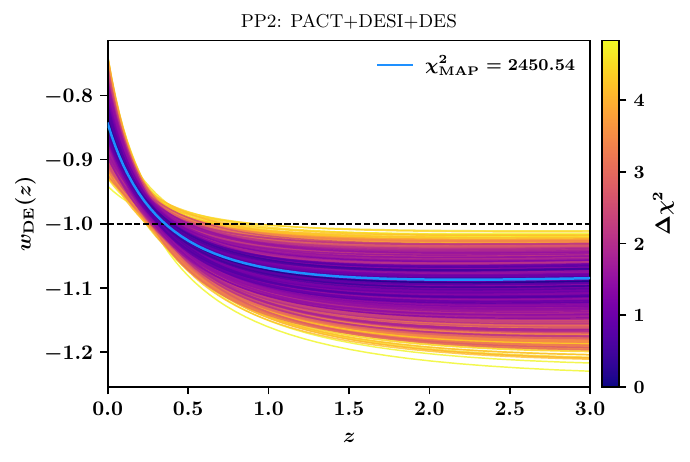}
\includegraphics[width=0.325\textwidth]{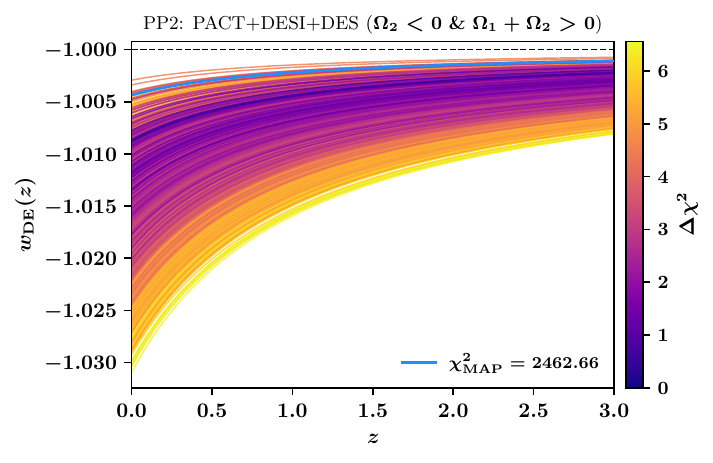}
\includegraphics[width=0.325\textwidth]{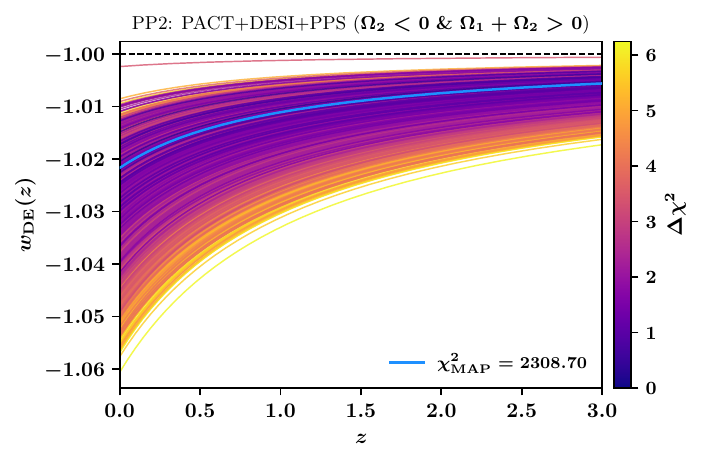}
\caption{Reconstructed PP2 EoS histories. Left: \texttt{PACT+DESI+DES}
with unrestricted priors. Middle and right: restricted multi-field
$k$-essence sector ($\Omega_2<0$, $\Omega_1+\Omega_2>0$) for
\texttt{PACT+DESI+DES} and \texttt{PACT+DESI+PPS}. 
}
\label{fig:w_reconstruction_pp2}
\end{figure*}
\begin{figure*}[t]
\centering
\includegraphics[width=0.325\textwidth]{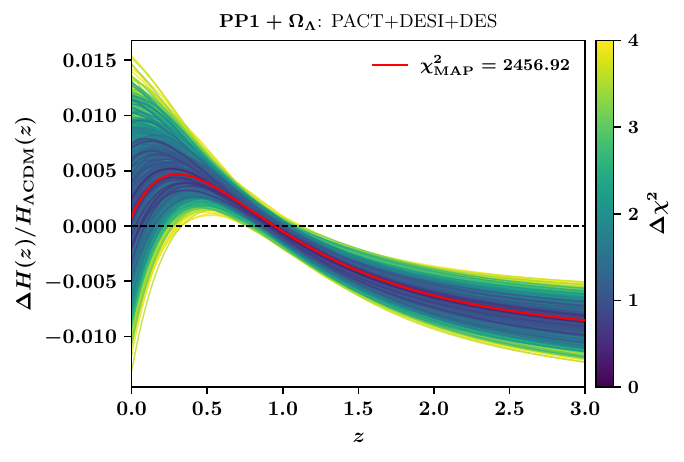}
\includegraphics[width=0.325\textwidth]{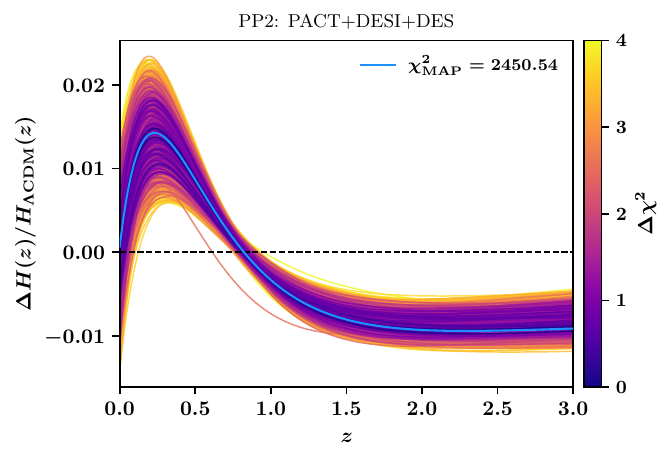}
\includegraphics[width=0.325\textwidth]{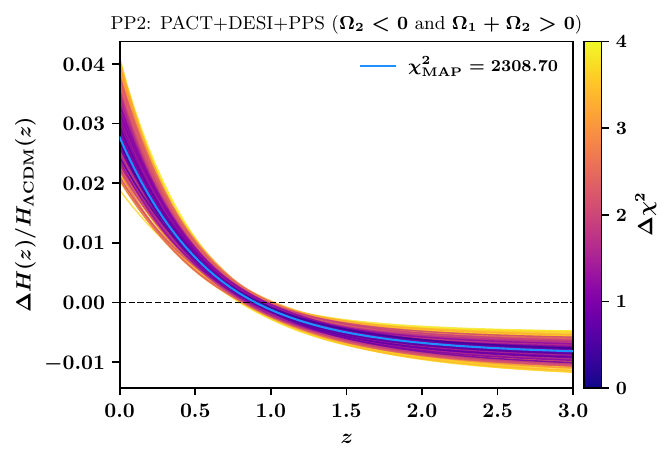}
\caption{Fractional deviations of the reconstructed expansion histories
from the Planck 2018 $\Lambda$CDM reference, $\Delta H(z)/H_{\Lambda{\rm
CDM}}(z)$, where $\Delta H(z)\equiv H(z)-H_{\Lambda{\rm CDM}}(z)$. 
Left:
PP1+$\Omega_\Lambda$ with $\Omega_\Lambda<0$ for \texttt{PACT+DESI+DES}.
Middle: PP2 with unrestricted priors for \texttt{PACT+DESI+DES}. Right:
restricted PP2 $k$-essence sector for \texttt{PACT+DESI+PPS}. Trajectories
are colored by $\Delta\chi^2$ relative to the
 MAP solution, shown by
the solid red (PP1) and blue (PP2) curves.
}
\label{fig:H_reconstruction}
\end{figure*}

Figure~\ref{fig:baseline_pp2} shows the PP2 constraints for the
\texttt{PR4+DESI}, \texttt{PACT+DESI}, \texttt{PR4+DESI+DES}, and
\texttt{PACT+DESI+DES} combinations. The additional coefficient $\Omega_2$
introduces a strong $\Omega_{\rm m}$--$\Omega_1$--$\Omega_2$ degeneracy,
allowing for richer DE dynamics than in PP1. With \texttt{PR4+DESI}, we
obtain $H_0=62.5^{+1.4}_{-2.1}\,{\rm km\,s^{-1}\,Mpc^{-1}}$,
$\Omega_{\rm m}=0.364^{+0.024}_{-0.018}$,
$\Omega_1=-3.27^{+0.59}_{-1.2}$, and $\Omega_2>3.53$, while
\texttt{PACT+DESI} gives $H_0=62.3\pm2.2\,{\rm km\,s^{-1}\,Mpc^{-1}}$,
$\Omega_{\rm m}=0.366^{+0.026}_{-0.024}$,
$\Omega_1=-3.23^{+0.98}_{-1.2}$, and $\Omega_2>2.81$ at $95\%$ CL.
Relative to PP1, PP2 shifts the \texttt{CMB+DESI} solution toward lower
$H_0$ and higher $\Omega_{\rm m}$, thereby \emph{increasing} the
discrepancy with the SH0ES determination of $H_0$.

Including \texttt{DES} substantially restricts this $\Omega_{\rm
m}$--$\Omega_1$--$\Omega_2$ degeneracy, bringing $H_0$ and $\Omega_{\rm
m}$ closer to the Planck $\Lambda$CDM predictions. We find
$H_0=67.12\pm0.55\,{\rm km\,s^{-1}\,Mpc^{-1}}$, $\Omega_{\rm
m}=0.3144\pm0.0055$, $\Omega_1=-1.06\pm0.32$, and $\Omega_2=2.67\pm0.86$
for \texttt{PR4+DESI+DES}, and $H_0=67.30\pm0.54\,{\rm
km\,s^{-1}\,Mpc^{-1}}$, $\Omega_{\rm m}=0.3124\pm0.0054$,
$\Omega_1=-0.96\pm0.33$, and $\Omega_2=2.35\pm0.89$ for
\texttt{PACT+DESI+DES}. Despite this shift in $H_0$ and $\Omega_{\rm m}$,
the preferred PP2 evolution remains characterized by statistically
significant $\Omega_1<0$, $\Omega_2>0$, with $\Omega_1+\Omega_2>0$. A
substantial fraction of the PP2 posterior obtained with
 unrestricted
priors lies outside the region satisfying the multi-field $k$-essence
conditions, $\Omega_2<0$ and $\Omega_1+\Omega_2>0$,
indicating that the DE evolution preferred by the data differs
from that allowed in the restricted $k$-essence sector.

\subsection{\texorpdfstring{$k$}{k}-essence-motivated priors}
\label{subsec:kessence}

Imposing the multi-field $k$-essence condition $\Omega_1>0$ for PP1
[Eq.~\eqref{eq:pp1_prior}] selects a qualitatively different parameter
region (Fig.~\ref{fig:physical_pp1}). For \texttt{PACT+DESI}, we obtain
$H_0=69.63^{+0.82}_{-1.10}\,{\rm km\,s^{-1}\,Mpc^{-1}}$, $\Omega_{\rm
m}=0.2908^{+0.0086}_{-0.0053}$, and $\Omega_1<0.290$ at $95\%$ CL. The
$H_0$--$\Omega_{\rm m}$ degeneracy allows the constraints to extend toward
higher values of $H_0$, although the marginalized constraint remains
discrepant with SH0ES at $\approx2.6\sigma$. Adding \texttt{DES}
substantially restricts the allowed DE parameter space, yielding
$\Omega_1<0.0635$, together with $H_0=68.57^{+0.31}_{-0.32}\,{\rm
km\,s^{-1}\,Mpc^{-1}}$ and $\Omega_{\rm m}=0.2996\pm0.0037$. The
\texttt{PACT+DESI+DES} result reflects the preference for $\Omega_1<0$
with  unrestricted priors, whereas the
$k$-essence condition shifts toward $\Omega_1=0$; the accompanying increase
in $H_0$ reflects the restriction of the posterior to the phantom sector,
which provides a poorer MAP fit for this data combination.

Imposing the multi-field $k$-essence conditions $\Omega_2<0$ and
$\Omega_1+\Omega_2>0$ for PP2 [Eq.~\eqref{eq:pp2_prior}] selects a region
qualitatively different from the
 unrestricted
PP2 posteriors (Fig.~\ref{fig:physical_pp2}). For \texttt{PACT+DESI}, we
obtain $H_0=70.58\pm0.87\,{\rm km\,s^{-1}\,Mpc^{-1}}$, $\Omega_{\rm
m}=0.2840\pm0.0068$, $\Omega_1=0.227^{+0.084}_{-0.097}$, and
$\Omega_2>-0.0763$ at $95\%$ CL. Compared with the PP1 $k$-essence case,
the additional PP2 freedom allows a larger upward shift in $H_0$, with
the inferred value consistent with SH0ES within
$\approx1.8\sigma$ CL.

Including the SH0ES-calibrated PantheonPlus sample (\texttt{PPS}) tightens
the constraints to $H_0=69.70^{+0.45}_{-0.47}\,{\rm km\,s^{-1}\,Mpc^{-1}}$,
$\Omega_{\rm m}=0.2897\pm0.0042$, $\Omega_1=0.118^{+0.044}_{-0.051}$, and
$\Omega_2>-0.0215$, while \texttt{DES} yields
$H_0=68.87^{+0.35}_{-0.39}\,{\rm km\,s^{-1}\,Mpc^{-1}}$, $\Omega_{\rm
m}=0.2975^{+0.0039}_{-0.0038}$, $\Omega_1=0.062^{+0.024}_{-0.036}$, and
$\Omega_2>-0.00686$. Both SN-Ia samples push $\Omega_2$ close to the
$\Omega_2=0$ boundary and reduce the upward shift in $H_0$, with
\texttt{DES} providing the strongest restriction. Nevertheless, nonzero DE
evolution remains allowed within the restricted PP2 sector. The
SH0ES-calibrated \texttt{PPS} combination retains a higher $H_0$ and
larger $\Omega_1$ than \texttt{DES}, indicating
larger departures from the cosmological-constant limit within
the restricted phantom sector.

While unrestricted PP2 accommodates phantom-divide
crossing, the restricted PP2 permits higher values of $H_0$ through non-crossing
phantom evolution. The inclusion of uncalibrated supernova observations,
however, substantially limits this upward shift. Further robustness tests varying $\sum m_\nu$, $N_{\rm eff}$, and $A_{\rm
L}$ are presented in Appendix~\ref{app:robustness}.


\subsection{AdS-like extension: PP1 with nCC}
\label{subsec:ncc}

We consider an anti-de Sitter (AdS)-like extension of PP1 by introducing a
negative cosmological constant (nCC) contribution, $\Omega_\Lambda<0$,
motivated by the appearance of AdS \textit{vacua} in string-theory
compactification and higher-dimensional constructions where the effective
four-dimensional vacuum energy can be
negative~\cite{Kachru:2003aw,Visinelli:2019qqu,Sen:2021wld,Mukherjee:2025myk}. Phenomenologically,
late-time acceleration is then driven by the dynamical PP1 sector, which
must  overcome
the negative vacuum contribution. 

Figure~\ref{fig:ncc_contours} shows the corresponding constraints. The
$\Omega_{\rm m}$--$\Omega_1$ constraints exhibit a clear
$\Omega_1$--$\Omega_\Lambda$ degeneracy, with increasingly negative
$\Omega_\Lambda$ accompanied by a shift toward larger $\Omega_1$. Relative
to PP1, the marginalized $\Omega_1$ constraints become narrower and shift
toward $\Omega_1=0$. 
The nCC has a negligible impact on the
$H_0$--$S_8$ constraints: for \texttt{PACT+DESI}, we find
$\Omega_1=0.014\pm0.080$ and $\Omega_\Lambda=-0.42^{+0.35}_{-0.29}$,
while for \texttt{PACT+DESI+DES} we obtain
$\Omega_1=-0.079^{+0.055}_{-0.046}$ and
$\Omega_\Lambda=-0.43^{+0.35}_{-0.30}$, retaining a mild preference for
late-time evolving DE with $\Omega_1<0$.

For \texttt{PACT+DESI+DES}, the marginalized $\Omega_\Lambda$ posterior is
asymmetric and non-Gaussian. Using \texttt{iminuit}~\cite{iminuit}, we find
$\Omega_{\Lambda,~\rm bf}=-0.734$ and $\Omega_{\Lambda,~\rm MAP}\simeq
-0.45$, compared with the posterior mean $-0.427$ and median $-0.391$.
Since $\Omega_\Lambda<0$ is imposed, the constraints characterize the
allowed nCC contribution rather than a preference over the $\Omega_\Lambda=0$
limit.

To further assess the significance of the nCC, we compute the profile
likelihoods shown in Fig.~\ref{fig:profiles} using \texttt{PROSPECT}~\cite{Holm:2023uwa}.
Profile likelihoods complement marginalized posteriors in the
presence of degeneracies and prior-volume effects~\cite{Herold:2024enb}.
The $\Omega_1$ profile has a minimum near $\Omega_{1, \rm min} \simeq-0.117$.
At the constant-pressure limit $\Omega_1=0$, we find $\Delta\chi^2\simeq
3.4$, between the $68\%$ and $95\%$ thresholds ($\Delta\chi^2=1$ and
$3.84$), corresponding to a nominal preference of about $1.8\sigma$ for
$\Omega_1<0$. In contrast, the $\Omega_\Lambda$ profile shows only a
weak variation over the range examined: since $\Delta\chi^2
\lesssim0.3$ between $\Omega_\Lambda\simeq-0.75$ and $-0.3$,
a broad range of negative vacuum contributions yields comparable profile likelihoods,
and the current data do not decisively prefer a nonzero nCC contribution.

\subsection{DE EoS and expansion history reconstruction}
\label{subsec:reconstruction}
\begin{figure*}[t]
\centering
\includegraphics[width=0.325\textwidth]{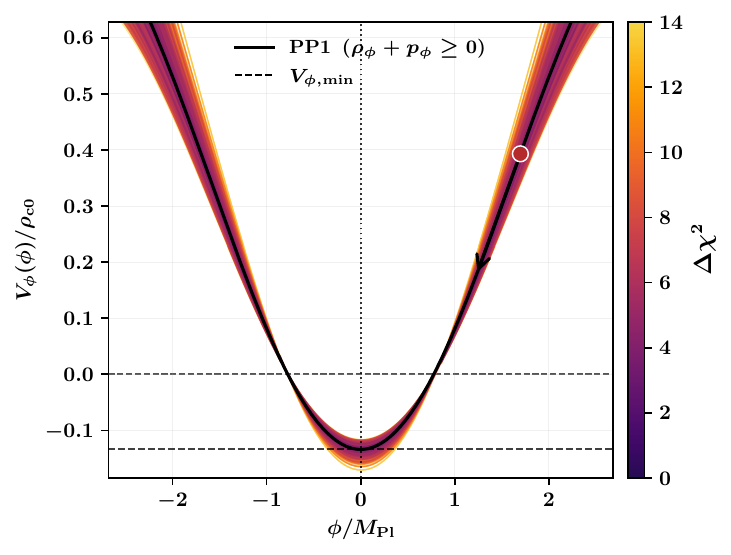}
\includegraphics[width=0.325\textwidth]{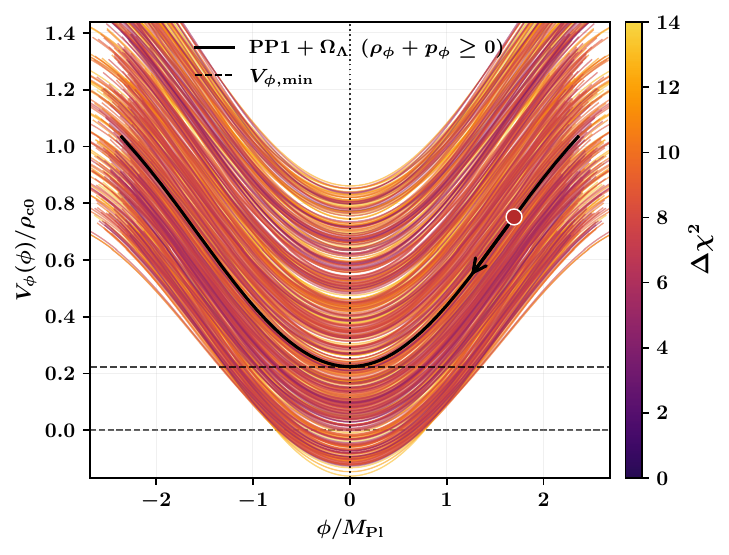}
\includegraphics[width=0.325\textwidth]{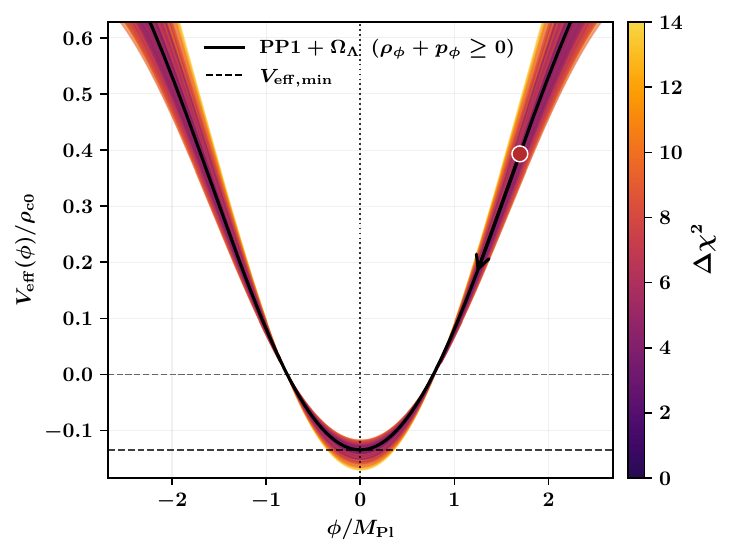}
\caption{Canonical scalar-potential reconstruction for
\texttt{PACT+DESI+DES}, retaining trajectories satisfying $\rho_\phi
+p_\phi\geq0$. Left: $V_\phi(\phi)$ for PP1. Middle and right:
$V_\phi(\phi)$ and $V_{\rm eff}(\phi)$ for PP1+$\Omega_\Lambda$ with
$\Omega_\Lambda<0$. Curves are color-coded by $\Delta\chi^2$, with the
best-fit shown in black. The field is shifted so that the future potential
minimum lies at $\phi=0$; arrows indicate the evolution toward it. The
negative-field branch is obtained by reflection and is shown only to
illustrate the two-sided potential shape.}
\label{fig:scalar_reconstruction}
\end{figure*}

Figure~\ref{fig:w_reconstruction} shows the reconstructed PP1 EoS
trajectories for \texttt{PACT+DESI+DES}. With
 unrestricted priors, the
allowed histories remain relatively close to $w_{\rm DE}=-1$, with
departures primarily occurring at low $z$. Imposing $\Omega_1>0$ restricts
the reconstruction to a thawing-like phantom branch with $w_{\rm DE}<-1$,
while the data favor only limited departures, with trajectories approaching
$w_{\rm DE}=-1$ as $\Omega_1\rightarrow0^+$. For PP1+$\Omega_\Lambda$,
the results for the evolving component are consistent with
thawing-quintessence-like evolution~\cite{Caldwell:2005tm,Scherrer:2007pu} with $w_{\rm DE}>-1$, while $w_{\rm
DE}=-1$ lies at $\Delta\chi^2\simeq3.4$, corresponding to a modest
$\approx1.8\sigma$ preference for dynamical DE. In this case, the
preferred late-time evolution is realized without requiring the evolving
component to be a fundamental phantom field.

\begin{figure*}[t]
\centering  
\includegraphics[width=\textwidth]{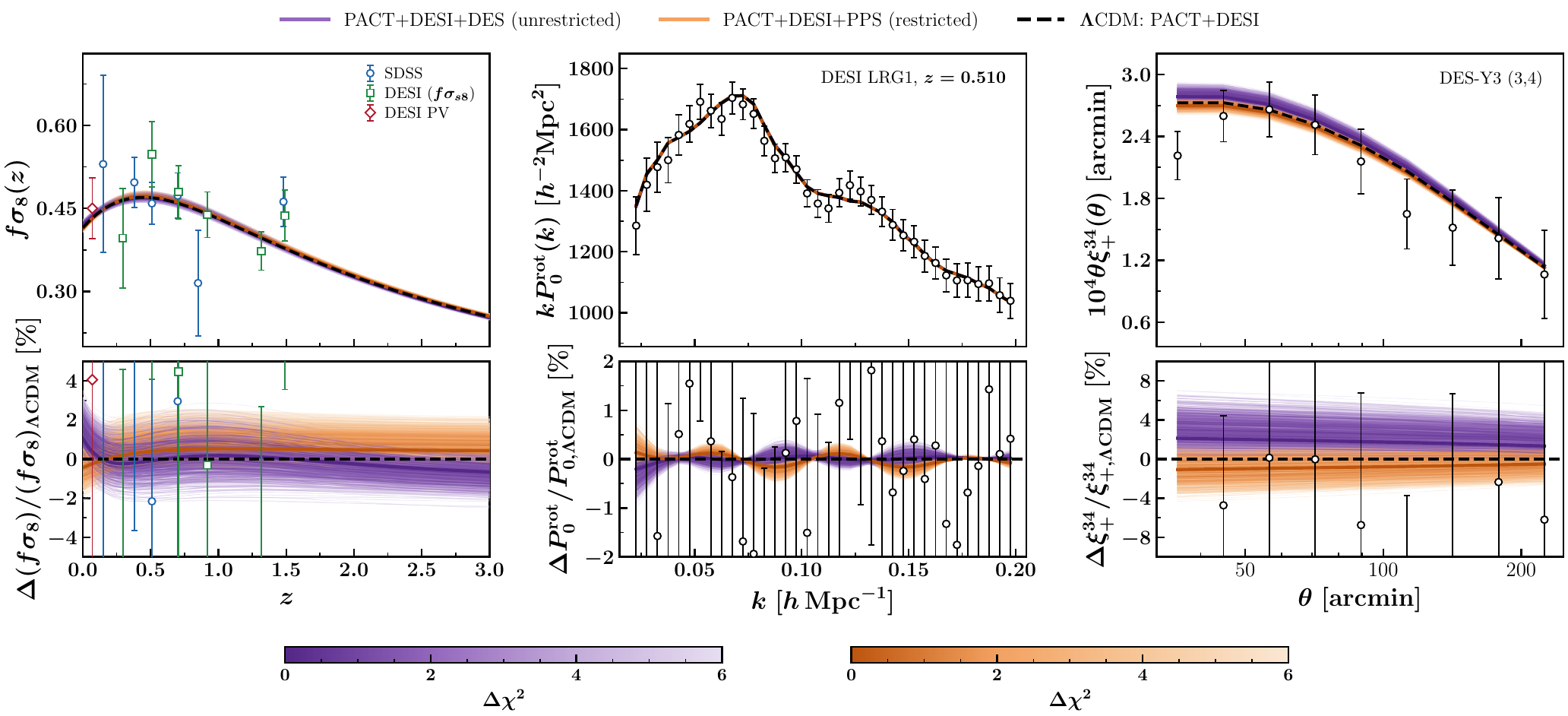}
\caption{LSS predictions for unrestricted PP2 (PACT+DESI+DES; 
purple) and restricted PP2 (PACT+DESI+PPS; orange).
Upper panels: $f\sigma_8$, $kP_0^{\rm rot}$ (DESI LRG1), 
and $\theta\xi_+^{34}$ (DES-Y3), with observational measurements.
Lower panels: percentage deviations from PACT+DESI $\Lambda$CDM 
(black dashed). Trajectories are colored by $\Delta\chi^2$ 
relative to their respective best fits.}
\label{fig:lss_pp2}
\end{figure*}

Figure~\ref{fig:w_reconstruction_pp2} shows the PP2 EoS reconstruction.
With
 unrestricted priors, the preferred
PP2 trajectory exhibits phantom crossing near $z\simeq0.4$, evolving from
quintessence-like behavior at low redshift to phantom-like behavior at
higher redshift.
{The physical interpretation of this quintom-like evolution depends on the adopted framework}~\cite{Vikman:2004dc,Feng:2004ad,Gialamas:2025pwv,Ozulker:2025ehg}.
In contrast, imposing $\Omega_2<0$ and
$\Omega_1+\Omega_2>0$ recovers
the background sector associated with assisted
super-acceleration and selects a narrower thawing-like phantom branch with
$w_{\rm DE}<-1$ for both \texttt{PACT+DESI+DES} and \texttt{PACT+DESI+PPS}, with departures from $w_{\rm DE}=-1$ favored at $>2\sigma$ CL. 

Figure~\ref{fig:H_reconstruction} shows the fractional deviations $\Delta
H(z)/H_{\Lambda{\rm CDM}}(z)$. A common feature of the preferred solutions
is a crossing of the $\Lambda$CDM reference around $z\simeq0.7$--$0.9$,
with $\Delta H/H_{\Lambda{\rm CDM}}>0$ at lower redshift and $\Delta
H/H_{\Lambda{\rm CDM}}<0$ at higher redshift. For PP1+$\Omega_\Lambda$,
the preferred trajectory first rises above the reference at low redshift,
reaches a maximum around $z\simeq0.3$--$0.4$, and then crosses to a lower
expansion rate near $z\simeq0.8$. PP2 with
 unrestricted priors shows a
non-monotonic evolution: $\Delta H/H_{\Lambda{\rm CDM}}$ peaks around
$z\simeq0.2$--$0.4$, close to the phantom crossing in $w_{\rm DE}$, and
subsequently crosses the $\Lambda$CDM reference near $z\simeq0.7$. The
restricted PP2 $k$-essence solution with \texttt{PACT+DESI+PPS}
 instead exhibits
a smoother, monotonic evolution, crossing $\Lambda$CDM around
$z\simeq0.9$. 
{Despite their different EoS trajectories, the preferred solutions share this redistribution of the late-time $H(z)$}~\cite{Mukherjee:2025ytj,Jiang:2024xnu}.
Importantly, the nonmonotonic departures from the $\Lambda$CDM
reference illustrate how the expansion history can exhibit distinct
redshift-dependent features without a substantial enhancement in $H_0$.

\subsection{Canonical scalar field Interpretation}
\label{subsec:scalar_fld}

We further examine a canonical scalar-field interpretation of PP1 by
reconstructing the corresponding potential~\cite{Sahni:2006pa,Mukherjee:2025myk}. The kinetic and potential
contributions are
\begin{equation}
K_\phi \equiv \frac{\rho_\phi(a)+p_\phi(a)}{2}\, , \quad V_\phi \equiv
\frac{\rho_\phi(a)-p_\phi(a)}{2}\, ,
\end{equation}
while the field evolution follows from
\begin{align}
\frac{{\rm d}\phi}{{\rm d}a} =
\pm\frac{\sqrt{\rho_\phi(a)+p_\phi(a)}}{aH(a)} \, .
\end{align}
A canonical reconstruction is therefore restricted to trajectories
satisfying $\rho_\phi+p_\phi\geq0$. For PP1,
\begin{align}
\frac{\rho_\phi+p_\phi}{\rho_{\rm c0}} &= -\frac{a\Omega_1}{3}, \\
\frac{V_\phi(a)}{\rho_{\rm c0}} &=
\Omega_{\phi,0}-\Omega_1+\frac{7}{6}a\Omega_1 ,
\end{align}
so that the canonical condition corresponds to $\Omega_1\leq0$. For
PP1+$\Omega_\Lambda$, the nCC provides an additional contribution to the
total potential,
\begin{align}
\frac{V_{\rm eff}(\phi)}{\rho_{c0}} =
\frac{V_\phi(\phi)}{{\rho_{c0}}}+\Omega_\Lambda \, ,
\label{eq:veff}
\end{align}
with $\Omega_\Lambda<0$. Figure~\ref{fig:scalar_reconstruction} shows the
reconstructed potentials for \texttt{PACT+DESI+DES}. For PP1,
$V_\phi(\phi)$ forms a relatively narrow family of potentials with a
minimum near $V_{\phi,\min}/\rho_{\rm c0}\simeq-0.13$. Introducing
$\Omega_\Lambda<0$ substantially broadens the allowed normalization of
$V_\phi(\phi)$, while the corresponding $V_{\rm eff}(\phi)$ remains
tightly clustered and closely resembles the PP1 reconstruction, with
$V_{{\rm eff},\min}/\rho_{\rm c0}\simeq-0.13$. Extending the reconstructed trajectories beyond the present epoch ($a>1$),
the effective potential develops a negative minimum, suggestive of a
possible AdS-like vacuum structure, although this regime lies beyond
the range directly constrained by the data.

\subsection{Implications for large-scale structure}
\label{subsec:lss}
{We examine whether measurements of structure growth
can distinguish between the DE histories associated with phantom
crossing and assisted super-acceleration}
\cite{Keeley:2025stf,Calderon:2022cfj}.
Figure~\ref{fig:lss_pp2} compares the predictions of 
{unrestricted PP2 for \texttt{PACT+DESI+DES} and
restricted PP2 for \texttt{PACT+DESI+PPS}
with the \texttt{PACT+DESI} $\Lambda$CDM reference.
We consider the growth observable $f\sigma_8(z)$ 
\cite{eBOSS:2020RSD,DESI:2024fullshape,Qin:2025DESIPV}, 
the DESI DR1 LRG1 galaxy power spectrum monopole at 
$z_{\rm eff}=0.510$ \cite{DESI:2024fullshape}, and 
the DES-Y3 cosmic shear correlation 
$\xi_+^{34}(\theta)$ 
\cite{DES:2021Amon,DES:2021Secco}.
The galaxy power spectrum is computed using one-loop 
infrared-resummed Eulerian perturbation theory 
implemented in \texttt{velocileptors}
\cite{Chen:2020REPT,Maus:2024velocileptors}, 
accounting for Alcock--Paczynski distortions and 
survey window convolution, with galaxy nuisance 
parameters profiled at each sample.
The shear predictions are obtained using the 
nonlinear matter power spectrum from \texttt{HMcode} 
\cite{Mead:2020vgs}, retaining only the gravitational 
lensing contribution.

Despite their qualitatively different DE histories, 
both PP2 scenarios yield similar predictions for 
$f\sigma_8(z)$ and the galaxy power spectrum.
The differences are more apparent in cosmic shear, 
with the unrestricted sector generally exhibiting 
an enhancement and the restricted sector a mild 
suppression relative to $\Lambda$CDM.
Nevertheless, these departures remain small compared 
with the observational uncertainties\footnote{The LSS measurements
are used for illustration rather than cosmological parameter inference.}.

\subsection{Model comparison}
\label{subsec:model_comparison}

Table~\ref{tab:chi2} summarizes the MAP $\chi^2$ differences for
\texttt{PACT+DESI+DES}, where the preference for dynamical DE is strongest.
CPL and PP2 with unrestricted priors give comparable, large improvements
in fit ($\Delta\chi^2_{\rm MAP}=-15.83$ and $-16.16$, respectively),
with PP2 providing a marginally better fit than CPL. 
Since CPL and PP2 introduce the same number of additional DE
parameters, their comparable improvements are obtained at
the same nominal model complexity.
PP1 and
PP1+$\Omega_\Lambda$ also improve the fit, albeit to a lesser extent
($-9.58$ and $-9.78$, respectively). 
Crucially, restricting to the $k$-essence sector substantially weakens
these improvements ($-6.28$ and $-4.05$ for PP1 and PP2, respectively),
indicating that the largest improvement in fit is associated with
DE histories outside the restricted $k$-essence sector considered here.

\squeezetable
\begin{table}[t]
\centering
\caption{MAP $\chi^2$ differences relative to $\Lambda$CDM for
\texttt{PACT+DESI+DES}. Negative $\Delta\chi^2_{\rm MAP}$ indicates an
improved fit over $\Lambda$CDM.}
\label{tab:chi2}
\renewcommand{\arraystretch}{1.35}
\setlength{\tabcolsep}{8pt}
\begin{tabular}{lcc}
\toprule
\textbf{Model} & $\chi^2_{\rm MAP}$ & $\Delta\chi^2_{\rm MAP}$ \\
\hline
$\Lambda$CDM         & $2466.71$ & $0.00$   \\
CPL                  & $2450.88$ & $-15.83$ \\
\hline
PP1                                       & $2457.12$ & $-9.58$  \\
PP1 ($\Omega_1>0$)                        & $2460.43$ & $-6.28$  \\
PP2                                       & $2450.54$ & $-16.16$ \\
PP2 ($\Omega_2<0,\ \Omega_1+\Omega_2>0$) & $2462.66$ & $-4.05$  \\
PP1+$\Omega_\Lambda$                      & $2456.92$ & $-9.78$  \\
\bottomrule
\end{tabular}
\end{table}

\section{Summary \& Discussion}
\label{sec:summary}

\begin{figure*}[t]
\centering
\includegraphics[width=0.32\textwidth]{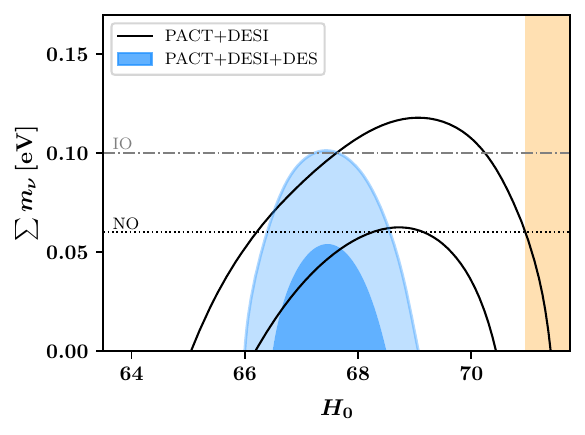}
\includegraphics[width=0.32\textwidth]{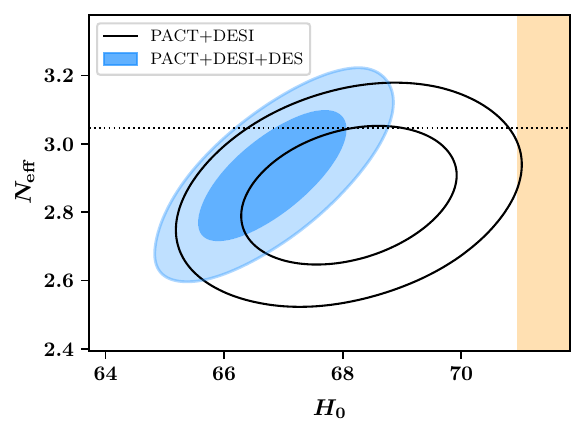}
\includegraphics[width=0.32\textwidth]{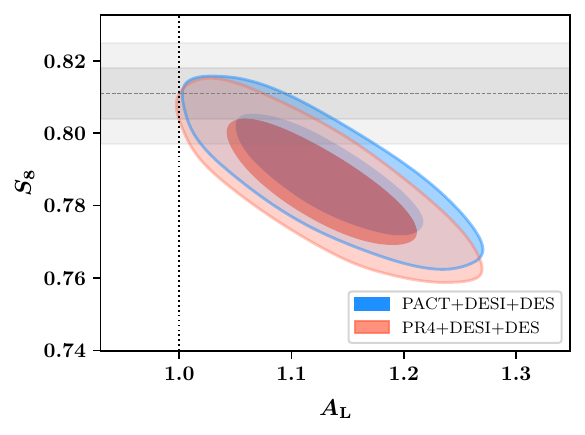}\\
\includegraphics[width=0.32\textwidth]{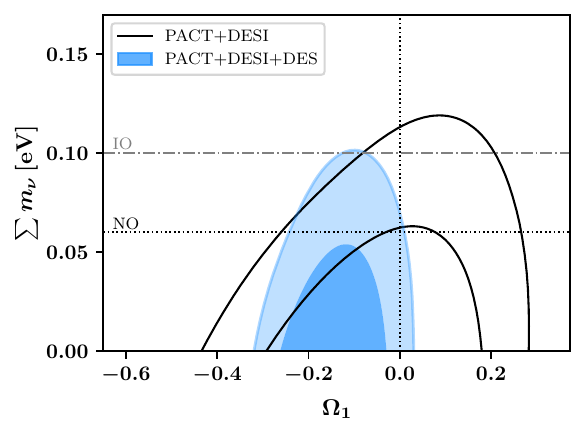}
\includegraphics[width=0.32\textwidth]{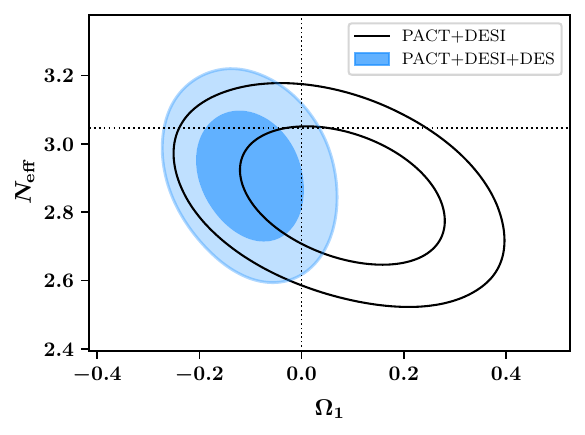}
\includegraphics[width=0.32\textwidth]{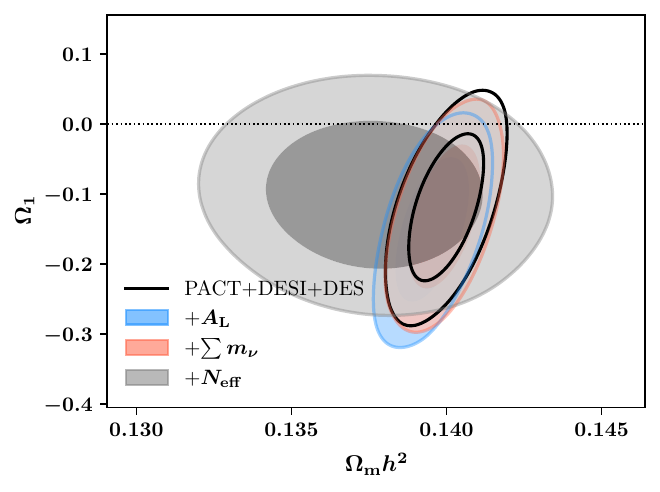}
\caption{Extended-parameter constraints for PP1. The panels show the
impact of varying $\sum m_\nu$, $N_{\rm eff}$, and $A_{\rm L}$ on $H_0$
and the inferred DE dynamics, together with the $\Omega_{\rm m}h^2
$--$\Omega_1$ comparison across the different extensions.}
\label{fig:extended_parameters}
\end{figure*}

We have adopted a pressure-parametrized description of dark energy to
investigate whether a common physical mechanism can simultaneously account
for the dynamical-DE behavior favored by DESI and address the $H_0$
discrepancy. Our central finding is that these two requirements select
\emph{different directions} in the extended DE parameter space explored here, pointing to
potentially distinct physical origins. With
 unrestricted priors, PP2 allows richer
evolution, including {quintom-like} phantom-divide crossing, but the corresponding
CMB+DESI solution shifts toward lower $H_0$. In contrast, imposing the
multi-field $k$-essence conditions {motivated by assisted super-acceleration} selects a thawing-phantom branch
and shifts $H_0$ upward, particularly for PP2.
The restricted PP2 sector reduces the discrepancy with SH0ES
to approximately $1.8\sigma$ for \texttt{PACT+DESI}. However, the inclusion
of DES SN-Ia substantially limits this upward shift,
and the improvement in fit over $\Lambda$CDM is considerably weaker than
in unrestricted PP2.

If the tantalizing hints of dynamical DE and the long-standing $H_0$
discrepancy persist, they
could
point to different aspects of new physics. This interpretation becomes
 compelling if residual observational and modeling systematics
are insufficient to account for these signals.

The PP1+$\Omega_\Lambda$ extension provides a complementary
interpretation. A negative vacuum contribution changes the DE sector's
composition, while the
preferred evolution of the PP component is
non-phantom and thawing-quintessence-like. This allows the dynamical
component to admit a canonical scalar-field interpretation without
introducing a fundamental phantom degree of freedom.
The scalar
reconstruction is consistent with this picture: the dynamical and
negative-vacuum contributions can vary while their combined
effective potential remains comparatively stable. However, the shallow
profile likelihood in $\Omega_\Lambda$ indicates that the current data do
not decisively prefer an nCC contribution.

The reconstructed expansion histories provide a direct kinematic
illustration of the central distinction of this work: dynamical DE
can manifest through changes in
the redshift evolution of $H(z)$, whereas the $H_0$ tension concerns its
present-day normalization, $H(z=0)$.
The resulting differences in the slope and curvature of $H(z)$ can lead
to distinct observable signatures in the higher-order cosmographic series,
through the deceleration and jerk parameters~\cite{Sahni:2002fz,Mukherjee:2025ytj}.
Complementary diagnostics, such as the geometrical $Om(z)$ diagnostic \cite{Sahni:2008xx}
and the expansion--growth consistency relation $\mathcal{R}$ \cite{Sen:2026zuc}, offer
independent avenues for testing departures from
$\Lambda$CDM.

The PP1 results are also robust to the additional parameter
extensions considered here.
Allowing $\sum m_\nu$ to vary has little impact on either the inferred DE
dynamics or $H_0$. The resulting constraints remain compatible with the
lower-mass region associated with the normal ordering (NO), while leaving
increasingly limited room for masses characteristic of the inverted
ordering (IO). Varying $N_{\rm eff}$ likewise leaves the inferred DE
dynamics largely unchanged, with a modest downward shift in $H_0$,
without improving agreement with SH0ES. Varying $A_{\rm L}$ instead
primarily affects the clustering amplitude, lowering the inferred $S_8$
through the $A_{\rm L}$--$S_8$ degeneracy
toward values favored by low-redshift weak-lensing observations~\cite{DES:2021wwk},
while leaving $H_0$ comparatively unchanged.

Future large-scale-structure measurements will be crucial for sharpening
the distinction between dynamical DE and the $H_0$ tension. While BAO and
SN-Ia primarily constrain the background distance--redshift relation,
full-shape clustering additionally probes the amplitude, scale dependence,
and redshift evolution of structure growth~\cite{DESI:2024hhd,Keeley:2025stf,Mukherjee:2024pcg,Raveri:2021dbu}.
Joint reconstructions of the expansion history and gravitational
response offer a complementary framework for investigating
cosmological tensions and dark energy dynamics
~\cite{Pogosian:2021mcs,Gallavotti:2026lja, Calderon:2022cfj, Mukherjee:2024ryz}. Upcoming DESI full-shape
analyses can therefore test whether the expansion history favored by BAO
and SN-Ia data is accompanied by a consistent growth history, while helping
to break degeneracies among the pressure parameters, $\Omega_m$, and
$H_0$. 

Complementary measurements from Euclid~\cite{Euclid:2019clj}, Rubin LSST~\cite{LSSTScience:2009jmu}, Roman, 4MOST,
and next-generation spectroscopic surveys such as Spec-S5, together with
improved CMB constraints, will extend these tests over a wider range of
scales and redshifts. Independent measurements of the expansion and growth histories
will therefore be crucial in establishing whether the DESI preference
for dynamical DE and the $H_0$ tension can be accommodated within a
common physical framework or instead require distinct explanations.

\squeezetable
\begin{table}[t]
\centering
\caption{Marginalized constraints on the PP1 extensions. }
\label{tab:constraints_ext}
\begingroup
\scriptsize
\renewcommand{\arraystretch}{1.05}
\setlength{\tabcolsep}{3pt}
\resizebox{\columnwidth}{!}{%
\begin{tabular}{@{}llcc@{}}
\toprule
\textbf{Model} & \textbf{Parameter}
& \texttt{PACT+DESI} & \texttt{PACT+DESI+DES} \\
\midrule
\multirow{5}{*}{PP1+$\sum m_\nu$}
& $H_0$ & $68.5\pm 1.1$ & $67.48\pm 0.55$ \\
& $\Omega_{\rm m}$ & $0.2995^{+0.0093}_{-0.010}$ & $0.3074\pm 0.0051$ \\
& $S_8$ & $0.8145\pm 0.0088$ & $0.8150\pm 0.0082$ \\
& $\Omega_1$ & $-0.02^{+0.14}_{-0.13}$ & $-0.132\pm 0.064$ \\
& $\sum m_\nu\,[{\rm eV}]$ & $<0.0917$ & $<0.0798$ \\
\midrule
\multirow{5}{*}{PP1+$N_{\rm eff}$}
& $H_0$ & $68.1\pm 1.1$ & $66.81\pm 0.78$ \\
& $\Omega_{\rm m}$ & $0.2963\pm 0.0088$ & $0.3085\pm 0.0051$ \\
& $S_8$ & $0.8046\pm 0.0082$ & $0.8060\pm 0.0082$ \\
& $\Omega_1$ & $0.08\pm 0.13$ & $-0.0998\pm 0.066$ \\
& $N_{\rm eff}$ & $2.85\pm 0.13$ & $2.91\pm 0.12$ \\
\midrule
\multirow{5}{*}{PP1+$A_{\rm L}$}
& $H_0$ & -- & $67.36\pm 0.54$ \\
& $\Omega_{\rm m}$ & -- & $0.3075\pm 0.0050$ \\
& $S_8$ & -- & $0.788\pm 0.011$ \\
& $\Omega_1$ & -- & $-0.150\pm 0.065$ \\
& $A_{\rm L}$ & -- & $1.132\pm 0.055$ \\
\bottomrule
\end{tabular}%
}
\endgroup
\end{table}

\appendix
\section{Robustness to extended scenarios}
\label{app:robustness}

Figure~\ref{fig:extended_parameters} shows the impact of extending PP1 by
allowing $\sum m_\nu$, $N_{\rm eff}$, and $A_{\rm L}$ to vary. A free
neutrino mass produces the expected anticorrelation between $H_0$ and $\sum
m_\nu$, while varying $N_{\rm eff}$ broadens the $H_0$ constraint by
modifying the pre-recombination expansion rate and hence the sound horizon.

For the neutrino-mass extension, we find $\sum m_\nu<0.0917\,{\rm eV}$
and $<0.0798\,{\rm eV}$ at $95\%$ CL for \texttt{PACT+DESI} and
\texttt{PACT+DESI+DES}, respectively. Allowing $\sum m_\nu$ to vary has
little impact on either $H_0$ or $S_8$. The DE constraints are also
stable: \texttt{PACT+DESI+DES} gives $\Omega_1=-0.132\pm0.064$. The
posteriors remain compatible with the normal ordering (NO) scale, $\sum
m_\nu\simeq0.06\,{\rm eV}$, while leaving increasingly limited room for
masses characteristic of the inverted ordering (IO)~\cite{Esteban:2024eli,Elbers:2025vlz}.

Allowing $N_{\rm eff}$ to vary results in $N_{\rm eff}=2.85\pm0.13$ for
\texttt{PACT+DESI} and $2.91\pm0.12$ for \texttt{PACT+DESI+DES}, both
consistent with the standard value $N_{\rm eff}=3.044$~\cite{Froustey:2020mcq,Bennett:2020zkv}
within approximately two standard deviations.
The corresponding $H_0$ constraints, $68.1\pm1.1$ and
$66.81\pm0.78\,{\rm km\,s^{-1}\,Mpc^{-1}}$, do not favor a higher $H_0$,
while $S_8$ remains stable at $\simeq0.805$. \texttt{PACT+DESI+DES} retains
$\Omega_1=-0.0998\pm0.066$,
 indicating
that the mild preference for late-time DE evolution persists when
$N_{\rm eff}$ is varied. 

To assess the impact of CMB lensing freedom, we allow the phenomenological
lensing amplitude $A_{\rm L}$~\cite{Calabrese:2008rt} to vary. We find $A_{\rm L}=1.132\pm0.055$
for \texttt{PACT+DESI+DES} and $1.126\pm0.057$ for
\texttt{PR4+DESI+DES}, corresponding to a $\sim2.2$--$2.4\sigma$
preference for $A_{\rm L}>1$. The $A_{\rm L}$--$S_8$ contours in
Fig.~\ref{fig:extended_parameters} exhibit a clear anti-correlation.
$A_{\rm L}>1$ can accommodate stronger smoothing of the CMB acoustic peaks
without requiring a larger physical matter-fluctuation amplitude, shifting
the inferred clustering amplitude to $S_8=0.788\pm0.011$ and
$0.786\pm0.012$ for \texttt{PACT+DESI+DES} and \texttt{PR4+DESI+DES},
respectively, while having little impact on $H_0$. The additional lensing
freedom also shifts $\Omega_1$ toward slightly more negative values, from
$-0.119\pm0.065$ to $-0.150\pm0.065$ for \texttt{PACT+DESI+DES}. This
shift arises through parameter degeneracies rather than a direct coupling
between $A_{\rm L}$ and the DE sector,
slightly strengthening
the preference for late-time evolving DE with $\Omega_1<0$.

\begin{acknowledgments}
PM thanks Anjan A. Sen for
comments and feedback on the manuscript. PM acknowledges support from the Korea Astronomy and Space Science
Institute (KASI) through the project ``Research on the Principles of the
Accelerating Expansion of the Universe'' (Project Code: 2026183201) and
high-performance computational resources from the \textit{Jindeok} HPC
cluster at KASI.
\end{acknowledgments}

\bibliographystyle{apsrev4-2}
\bibliography{refs}

\end{document}